\documentclass[aps,physrev,a4paper,superscriptaddress,nobibnotes, preprintnumbers,amsmath,amssymb]{revtex4-2}

\usepackage{mathtools}
\usepackage{bm}
\usepackage{microtype}
\usepackage{graphicx}
\usepackage{xcolor}
\usepackage{hyperref}

\ifdefined\CleanManuscript
  \newcommand{\revisionstyle}{}
  \AtBeginDocument{\hypersetup{hidelinks}}
\else
  \newcommand{\revisionstyle}{\color{blue}\hypersetup{allcolors=blue}}
\fi

\hypersetup{
  pdfauthor={Patrick Jenny, Hossein Gorji, Florian Kogelbauer},
  colorlinks=true,
  linkcolor=blue!55!black,
  citecolor=blue!55!black,
  urlcolor=blue!55!black
}

\newcommand{\R}{\mathbb{R}}

\newcommand{\dd}{\,\mathrm d}

\newcommand{\cF}{\mathcal F}

\begin{document}

\title{A Stroboscopic Memory Model for Reconstructing Apparent Many-Particle Dynamics from a Single Generating Trajectory}

\author{Patrick Jenny}
\email{jenny@ifd.mavt.ethz.ch}
\affiliation{{Institute of Fluid Dynamics, ETH Zurich, ML H 32,
  Sonneggstrasse 3, 8092 Z\"urich, Switzerland}}

\author{Hossein Gorji}
\email{mohammadhossein.gorji@empa.ch}
\affiliation{{Mathematics Section, \'Ecole polytechnique f\'ed\'erale de Lausanne (EPFL),
  Station 8, Building MA, CH-1015 Lausanne, Switzerland}}
\affiliation{{Laboratory for Computational Engineering, Empa, 8600 Dübendorf, Switzerland}}

\author{Florian Kogelbauer}
\email{florian.kogelbauer@kaust.edu.sa}
\affiliation{{King Abdullah University of Science and Technology (KAUST), CEMSE Division,
  Thuwal, 23955-6900, Saudi Arabia}}

\date{\today}

\begin{abstract}
We propose a mathematical model showing how several structural features of many-particle dynamics can be reconstructed from a single memory-bearing trajectory. The basic construction uses a rolling retarded memory window of length $\Delta$: the current point of the trajectory interacts with the immediately preceding segment of the same trajectory. Apparent particles are not postulated as independent entities, but arise as stroboscopic samples over one phase cycle. We show how a retarded memory integral formally approaches weighted many-body force sums under slow cycle evolution and phase quadrature, {introduce species labels and separate photon-like kinematics}, discuss Lorentz-covariant relativistic extensions, and introduce a geometrical interpretation of gravitation based on a memory metric. Further, we consider unresolved quasi-periodic phases, which produce effective classical uncertainties and phase-correlated fluctuations.
\end{abstract}

\maketitle

\section{Introduction}
Many standard descriptions of physics begin with a plurality of objects: many point particles, many field modes, or many degrees of freedom in a configuration space. The question explored here is whether part of this apparent plurality can be reinterpreted as a reconstruction from one underlying object.  The object in this paper is a single generating trajectory with memory from which the observed multi-particle picture is then obtained by sampling the trajectory over short internal phase cycles.\\
We present a framework in which we show how structures that normally require many entities can be mimicked or reorganized through one trajectory, a memory kernel, and a sampling rule. The particular non-gravitational memory forces, memory-generated gravitational metric, and unresolved hidden-phase process considered below are examples to illustrate the flexibility of this approach, not unique prescriptions or derivations of the corresponding physical laws. We stress that their mathematical foundations and physical implications require further investigation.\\
Related ideas exist in the context of Wheeler's one-electron idea, reported by Feynman, who asked whether many electron and positron occurrences might be regarded as different appearances of one space-time object.  Feynman's space-time interpretation of antiparticles and Stueckelberg's related formulation already show that particle identity may be subtle in space-time \,\cite{Feynman1949,FeynmanNobel,Stueckelberg1941}.  Bohmian mechanics, Nelson-type stochastic mechanics, Madelung's hydrodynamic form, pilot-wave analogues, and cellular-automaton interpretations all illustrate that deterministic, trajectory-based, or sub-quantum pictures can reproduce selected quantum-like behavior, though with important restrictions \,\cite{Bohm1952,Durr2009,Nelson1966,Madelung1927,tHooft2016,Couder2005,Bush2015}. We also mention a related path-memory trajectory model presented by Oza, Rosales, and Bush for walking droplets~\cite{Oza2013}. The present model is distinct from these approaches, but it is motivated by the same broad question: which aspects of apparent particle physics are fundamental, and which might be reconstructed? \\
The guiding idea is simple: one curve is sampled many times and the samples are interpreted as apparent particles.  Interactions among the apparent particles are reconstructed from a memory of the same curve, retarded in the model parameter. { We mention that organizing a delayed trajectory by cycle and phase also appears in the spatiotemporal description of long-delay systems~\cite{Marino2018} where the pair force acts along the stored cycle. Its phase dependence determines the accuracy of force quadrature, while the change of the trajectory between cycles determines the error in treating the interaction as instantaneous.}\\ 
The paper is organized as follows.
Section~\ref{sec:basic-model} introduces the {preferred-frame memory} model.
Section~\ref{sec:classical-limit} explains its relation to classical many-body systems.
Section~\ref{sec:B21-example} gives a concrete planar example in $B^{2,1}$.
Section~\ref{sec:multi-species} extends the construction to multiple species and a photon-like sector. Section~\ref{sec:quasiperiodic} introduces quasi-periodic unresolved phases and apparent uncertainty. Section~\ref{sec:relativity} considers proper-time sampling and a Lorentz-covariant memory-force example, and Section~\ref{sec:gravity} introduces a Lorentz-covariant weak-field memory-metric ansatz for gravity. Finally, the paper concludes with Section~\ref{sec:conclusions}.

\section{Basic model}
\label{sec:basic-model}

\subsection{Single trajectory and stroboscopic apparent particle packets}

\begin{figure}
	\begin{center}
		\begin{tabular}{cc}
		\includegraphics[width=9cm]{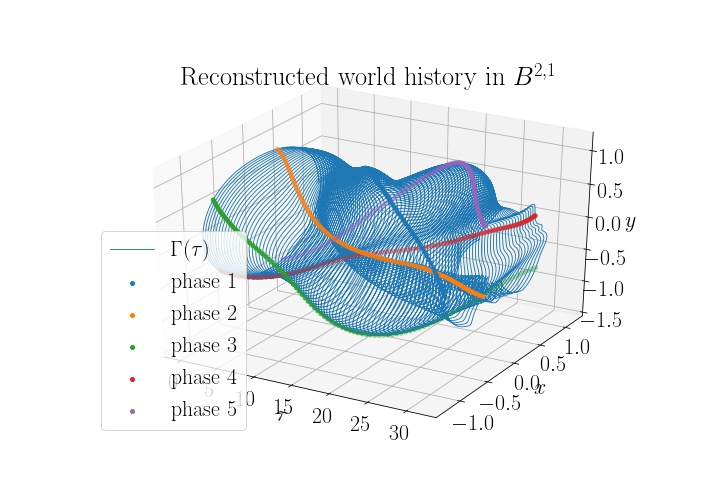}&
		\includegraphics[width=6cm]{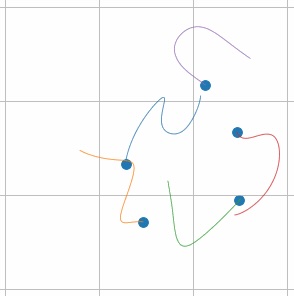}	
		\end{tabular}
	\end{center}
	\begingroup\color{black}\hypersetup{linkcolor=black}
	\caption{Left: Numerical example of a generating trajectory in $B^{2,1}$ (discussed in section~\ref{sec:B21-example}). The purple, orange, red, green and blue points mark the evolution of five apparent particles arising as successive stroboscopic samples at fixed phase
	offsets across model cycles  with $\tau=k\Delta+i\delta$. Right: The five apparent particles in $\mathbb R^2$ at the model time $\tau=125$ with short sections of their immediate past trajectories.}
	\label{f_world_trajectory}
	\endgroup
\end{figure}

We consider a generating trajectory $\Gamma(\tau)=(T(\tau), Q(\tau), P(\tau))$ in {the extended phase space $\R\times\R^d\times\R^d$, whose space-time projection lies in $B^{d,1}=\R^d\times\R$,} with  spatial coordinate $Q(\tau)\in\R^d$, momentum $ P(\tau)\in\R^d$ and time $T(\tau)\in\R$, where $\tau$ is a model time parameter and $d\in\{1,2,3\}$ the spatial dimension. The dynamics of $\Gamma$ is assumed to return to a location $Q(\tau)$ close to $Q(\tau-\Delta)$ after a cycle of length $\Delta>0$. We then choose an integer $m\geq 2$ and define the phase spacing
\begin{equation}
  \delta=\frac{\Delta}{m},
\end{equation}
which leads to the stroboscopic packet
\begin{equation}
  q_i^k=Q(k\Delta+i\delta)\qquad\text{and}\qquad
  p_i^k=P(k\Delta+i\delta),\qquad i=0,\ldots,m-1
  \label{eq:stroboscopic-samples-didactic}
\end{equation}
representing the apparent $m$-particle packet associated
with cycle $k$. The samples are grouped by their cycle index, but need not be simultaneous in physical coordinate time. A simultaneous configuration for a chosen observer
can instead be reconstructed by interpolating the apparent worldlines between successive samples of each phase and evaluating them at a common coordinate time, as discussed
in Section~\ref{sec:relativity}.\\
Thus the model distinguishes between the underlying object $(Q(\tau),P(\tau))$ and the reconstructed or apparent object $\{(q_i^k,p_i^k)\}_{i=0}^{m-1}$.
For illustration, the left plot in Fig.~\ref{f_world_trajectory} depicts a numerical example, discussed in detail in Section~\ref{sec:B21-example}, of a generating trajectory in the space $B^{2,1}$. The purple, orange, red, green and blue points mark the evolution of five apparent particles arising as  successive stroboscopic samples at fixed phase
offsets across model cycles with $\tau=k\Delta+i\delta$. The perceived dynamics in $\mathbb R^2$ is shown in the right plot of Fig.~\ref{f_world_trajectory}, where five apparent particles at $\tau=125$ with short sections of their immediate past trajectories are depicted.

\subsection{Trajectory dynamics based on rolling retarded memory window}

The dynamics of the trajectory $(Q,P)$ is described by the implicit rolling-memory law
\begin{align}
Q(\tau)-Q(\tau-\Delta)
&=T'(\tau)\Delta\,v(P(\tau))\ \ \ \text{and}
\label{eq:implicit-Q-didactic}\\[3pt]
P(\tau)-P(\tau-\Delta)
&=T'(\tau)\Delta
\underbrace{
	\int_{-\infty}^{0}
	\widetilde W(\sigma)
	f\bigl(Q(\tau),Q(\tau+\sigma)\bigr)\dd\sigma
}_{\widetilde F(\tau)},
\label{eq:implicit-P-didactic}
\end{align}
where $v(\cdot)$ is an apparent velocity,  $f(\cdot,\cdot)$ is a pair force and
$\widetilde{W}(\cdot)$ is a kernel function which satisfies
\begin{equation}
\widetilde W(\sigma)\geq0
\label{eq:kernel-normalization-didactic}
\ \ \
\text{and}
\ \ \ 
{
\int_{-\infty}^0\widetilde W(\sigma)\dd\sigma=1.
}
\end{equation}
Here we consider kernels such that 
\begin{equation}
\operatorname{supp}\widetilde W\subset[-\Delta,0],
\label{eq:kernel-support-didactic}
\end{equation}
and to avoid direct self-interaction of the point $Q(\tau)$ with itself, the kernel is assumed to be suppressed near zero, that is, 
\begin{equation}
\widetilde W(\sigma)\approx0\qquad\text{for }|\sigma|<\varepsilon_0.
\label{eq:local-exclusion-didactic}
\end{equation}
Note that in this formulation the force at the present point $Q(\tau)$ is generated by a memory of the immediately preceding trajectory segment of length $\Delta$.
To close the system we define the pair force
\begin{equation}
f(x,y)=\frac{y-x}{\|y-x\|}\frac{\dd U}{\dd r}\Big|_{r=\|y-x\|},
\label{eq:pair-force-didactic}
\end{equation}
{where we assume that $U'$ is continuous and $U'(0)=0$, and extend the force to coincidence by $f(x,x)=0$.} For a massive sample $\mu>0$ we use the velocity
\begin{equation}
  v(p)=\nabla_p E(p)
  \qquad\text{with}\qquad
  E(p)=\sqrt{\mu^2c^4+c^2\|p\|^2},
  \label{eq:massive-velocity-didactic}
\end{equation}
where $c$ is the speed of light for which we obtain
\begin{equation}
  v(p)=\frac{c^2p}{E(p)}=\frac{c^2p}{\sqrt{\mu^2c^4+c^2\|p\|^2}}.
\end{equation}
The resulting bound $\|Q(\tau)-Q(\tau-\Delta)\|<c\Delta$ concerns
successive samples of the same label, but does not bound $Q'(\tau)$ itself. We emphasize at this point that the generating curve is an abstract encoding object, not a causal worldline.\\
Because the force retains a full cycle of memory, specifying only
position and momentum at $\tau=0$ is insufficient: the preceding continuous histories
$(Q_-,P_-)$ on $[-\Delta,0]$ must also be supplied. Their endpoint must agree
with the state predicted by the same rolling-memory law. Evaluating
Eqs.~\eqref{eq:implicit-Q-didactic}--\eqref{eq:implicit-P-didactic} at
$\tau=0$ therefore gives
\begin{align}
Q_-(0)-Q_-(-\Delta)&=\Delta v(P_-(0))\ \ \ \text{and}\\
P_-(0)-P_-(-\Delta)&=\Delta\int_{-\Delta}^0\widetilde W(\sigma)
 f(Q_-(0),Q_-(\sigma))\dd\sigma .
\label{eq:history-compatibility}
\end{align}
The first condition relates the displacement over the initial cycle
to the velocity associated with the endpoint momentum, while the second equates
the momentum change to $\Delta$ times the memory force evaluated at that
endpoint. Together they allow the prescribed past to join continuously
onto the subsequent motion, without resetting the state when the calculation starts: Thus the stored cycle, rather than a single position and momentum, constitutes the initial state of the model.
This also implies that the apparent particle state in our framework does not, in general, constitute a closed Markovian description, since the unresolved portions of the generating history may influence its subsequent evolution.

\subsection{Effective fields as memory reconstructions}

To characterize the spatial interaction between the current point of the generating trajectory and a point in its history, we introduce a prescribed radial pair-interaction potential energy $U:[0,\infty)\rightarrow\mathbb R$. Then the memory force can be represented as a field-like object as follows. Since
$U(r)$ is a potential energy, the corresponding potential per unit test
mass is defined by
\begin{equation}
\Phi(x;\tau)
=
\frac{1}{\mu(\tau)}
\int_{-\Delta}^{0}
\widetilde W(\sigma)\,
U\!\left(\|x-Q(\tau+\sigma)\|\right)
\dd\sigma .
\end{equation}
Here {$\mu(\tau)>0$ assigns an inertial mass to each phase, with
$\mu(\tau+\Delta)=\mu(\tau)$ so that each persistent particle label keeps
its mass across cycles. 
Note that the decomposition of the effective interaction into a temporal memory kernel and a spatial pair-interaction potential is not necessarily unique. Although normalization of the memory kernel eliminates the multiplicative ambiguity between the two, their separate identifiability generally depends on the resolution of the trajectory observations and additional assumptions on the admissible kernels and potentials.
\\
The mass $\mu$ in that label's dispersion relation
is this same mass and a constant assignment recovers the preceding
single-species case. Taking the spatial gradient at fixed $\tau$ and
fixed source history gives the}
force on a sample of mass $\mu(\tau)$ at location $x$, that is,
\begin{equation}
F(x; \tau)
=
-\mu(\tau)\,
\nabla_x \Phi(x;\tau) ,
\end{equation}
and the associated nonrelativistic acceleration field is
\begin{equation}
A(x; \tau)
=
\frac{F(x; \tau)}{\mu(\tau)}
=
-\nabla_x \Phi(x;\tau) .
\end{equation}
For continuous label dynamics $\dot p=F$, the relativistic acceleration is
$\dot v=(c^2/E)(I-vv^{\mathsf T}/c^2)F$, where, at finite $\Delta$, we use
$[v(p_i^k)-v(p_i^{k-1})]/\Delta$.
Note that, at fixed source history, $\Phi$ generally depends on the test mass.
Mass-independent acceleration requires the force to scale with that
mass, for example through $U=\mu(\tau)u$ with $u$ independent of the test
mass.\\
The memory integral is a compact way of saying that the apparent force on the current sample is caused by correlations with the immediately preceding phase of the same generating trajectory. The reconstruction uses the preferred frame defined by the model clock for the choice of time $T=\tau$. Retardation refers to earlier values of this clock, not to light-cone propagation of an independent field.

\section{Consistency with classical many-particle systems}
\label{sec:classical-limit}

We now examine when the rolling-memory force can be interpreted as an instantaneous many-body force. If the apparent configuration changes little from one cycle to the next, each source position from the preceding cycle can be approximated by its value at the same phase in the current cycle. If the weighted pair force also varies smoothly with phase, phase quadrature then gives a weighted sum of pair forces among the apparent particles. We develop this formal approximation and then consider the two-scale limit $\Delta\to0$, retaining the internal phase as a particle label.

\subsection{Riemann-sum interpretation}
\label{sec:riemann-interpretation}

Introduce the internal phase coordinate $\theta\in[-1,1)$ and write
\begin{equation}
  q^k(\theta)=Q((k+\theta)\Delta)
  \qquad\text{and}\qquad
  p^k(\theta)=P((k+\theta)\Delta).
\end{equation}
{Note that the negative phases $\theta'<0$ obey
$q^k(\theta')=q^{k-1}(\theta'+1)$, and for $\theta\in[0,1)$ the continuum phase-force is exactly}
\begin{align}
	F^k(\theta)=\widetilde F(\tau=(k+\theta)\Delta)=
	\int_{\theta-1}^{\theta}
	W(\theta,\theta')
	f\bigl(q^k(\theta),q^k(\theta')\bigr)\dd\theta'
\end{align}
with 
\begin{align}
  	W(\theta,\theta')=\widetilde{W}((\theta'-\theta)\Delta)\ \Delta.
\end{align}
For equally spaced phases $\theta_i=i/m$, the Riemann approximation is
\begin{align}
	F^k(\theta_i)\approx
	\frac{1}{m}\sum_{j=i-m}^{i-1}
	W(\theta_i,\theta_j)
	f\bigl(q^k(\theta_i),q^{k}(\theta_j)\bigr),
\end{align}
which is a weighted force sum with current- and previous-cycle sources. Interpreting this as an instantaneous many-particle force involves
two separate approximations.\\
First, the apparent configuration must change
little from one cycle to the next. Let $\eta_k$ denote the largest displacement between corresponding phases in successive cycles.
Replacing a previous-cycle source by its current-cycle position is
justified when this displacement is small on the length scale over which
the pair force changes appreciably, and if the force change per unit source
displacement remains bounded, the resulting correction decreases in
proportion to $\eta_k$.\\
Second, the phase spacing $1/m$ must resolve the variation of both
the memory weight and the pair force along the stored trajectory. The
factor $W(\theta_i,\theta_j)/m$ approximates the memory weight of one phase
interval. When the weighted force varies smoothly across these intervals,
with a bounded rate of change, the Riemann-sum error decreases in
proportion to $1/m$. Thus small motion between cycles and fine phase
sampling control different errors: increasing $m$ alone does not remove
the effect of using previous-cycle positions.

\subsection{Two-scale limit}

The limit $\Delta\to0$ is meaningful only if the internal phase structure is retained.
We therefore compare trajectories with progressively shorter
encoding cycles whose initial histories satisfy the endpoint matching
conditions and approach the same position and momentum profiles when
plotted against phase. The spatial pattern of the reconstructed packet
is kept finite as the cycle is shortened. The slow time $t=k\Delta$
tracks the evolution of this pattern, while $\theta$ continues to
identify the labels within a cycle. Over the time interval of interest,
we assume that the profiles and their cycle-to-cycle changes divided by
$\Delta$ approach smooth limiting values throughout the phase cycle, that is,
\begin{equation}
  q^k(\theta)\to q(t,\theta)
  \qquad\text{and}\qquad
  p^k(\theta)\to p(t,\theta).
\end{equation}
The limiting profiles are periodic in $\theta$, since advancing
by one phase cycle returns to the same label. Finite label velocities
make the displacement $\eta_k$ of Section~\ref{sec:riemann-interpretation}
shrink with $\Delta$, so previous-cycle and current-cycle source
positions coincide in this limit.\\
We also keep the normalized memory-weight profile fixed as a
function of the fraction of a cycle elapsed, including the relative
width of the short-lag exclusion. As the memory window shrinks, the
amplitude of $\widetilde W$ therefore scales as $1/\Delta$, while
$W(\theta,\theta')$ remains fixed in phase coordinates. Under these
assumptions, the cycle increments divided by $\Delta$ become the
velocity and force of each reconstructed label, that is, 
\begin{align}
  \partial_t q(t,\theta)&=v(p(t,\theta))\qquad\text{and}\label{eq:phase-pde-q-didactic}\\
  \partial_t p(t,\theta)&=\int_{\theta-1}^{\theta}W(\theta,\theta')
  f(q(t,\theta),q(t,\theta'))\dd\theta'.
  \label{eq:phase-pde-p-didactic}
\end{align}
Applying the phase quadrature of
Section~\ref{sec:riemann-interpretation} after this continuous-time
limit gives the finite-particle approximation $\dot q_i=v(p_i)$,
together with
\begin{equation}
  \dot p_i(t)=\frac1m\sum_{j=0}^{m-1}W_{ij}
  f\bigl(q_i(t),q_j(t)\bigr).
\end{equation}
Here $q_i(t)$ and $p_i(t)$ represent the variables at phase
$\theta_i=i/m$, and $W_{ij}$ is the memory weight for the lag from source
phase $j$ to receiving phase $i$, measured modulo one cycle.
The $1/m$ normalization gives a weighted mean interaction, whereas an
unnormalized sum of equal-strength particle forces requires a factor
$m$ in the coupling. This continuum description relies on the stated
assumptions and convergence for arbitrary initial histories is not
established here.

\section{Concrete planar example in \texorpdfstring{$B^{2,1}$}{B2,1}}
\label{sec:B21-example}

\begin{figure}
	\begin{center}
		\begin{tabular}{cc}	
			\includegraphics[width=7.4cm]{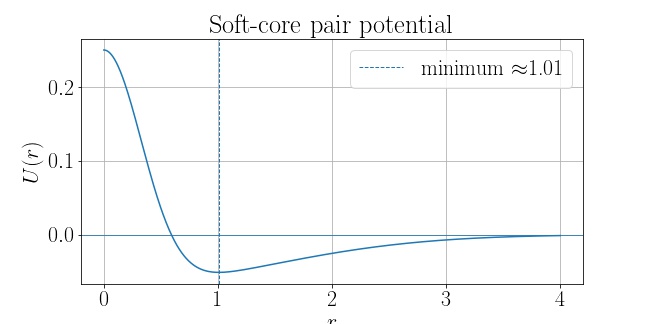}&
			\includegraphics[width=7.4cm]{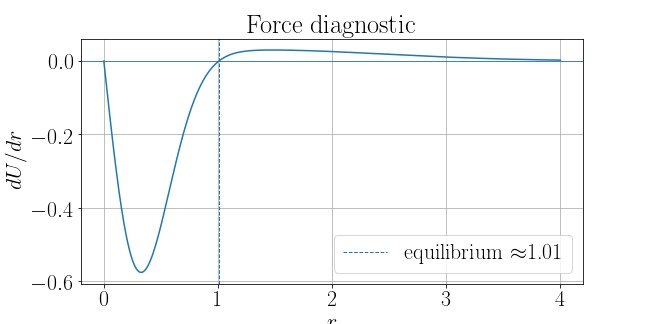}	
		\end{tabular}
	\end{center}
	\caption{Left: Potential $U(r)$. Right: Pair-force $dU(r)/dr$  used for the numerical test case}
	\label{f_potential}
\end{figure}

\begin{figure}
	\begin{center}
		\includegraphics[width=8cm]{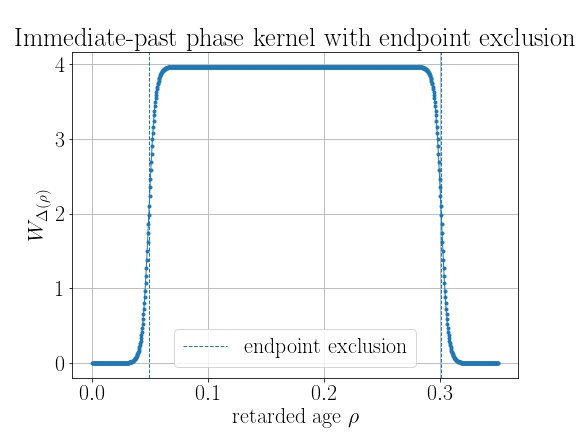}\\		
	\end{center}
	\begingroup\color{black}\hypersetup{linkcolor=black}
	\caption{Kernel function used for the numerical test case.}
	\label{f_kernel}
	\endgroup
\end{figure}

\begin{figure}
	\begin{center}
		\begin{tabular}{cc}
			\includegraphics[width=7.4cm]{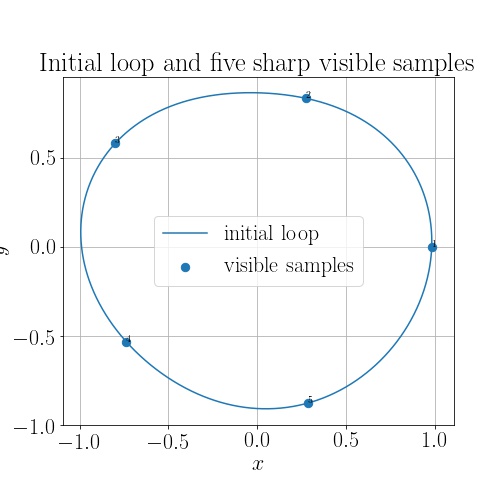}&	
			\includegraphics[width=7.4cm]{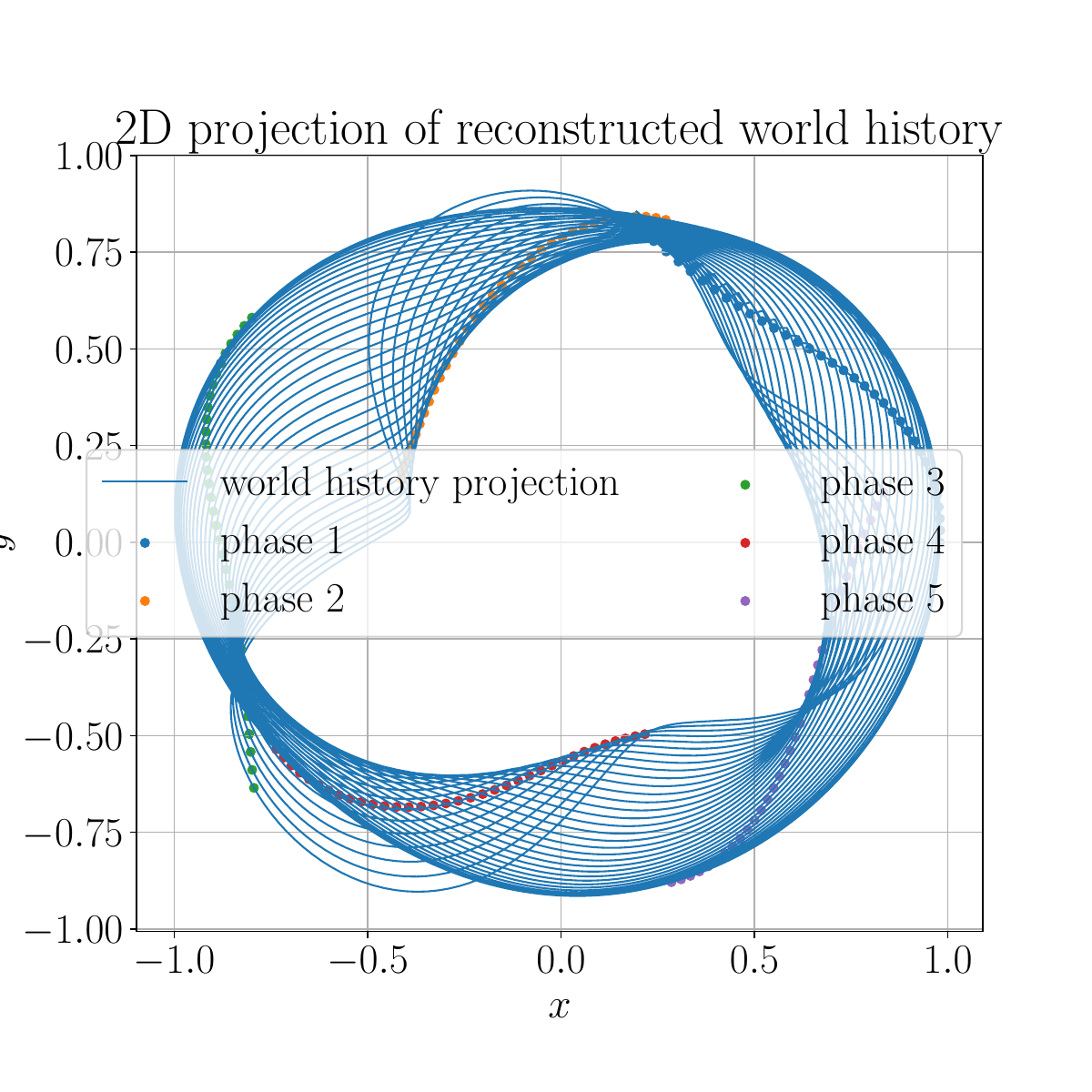}	
		\end{tabular}
	\end{center}
	\begingroup\color{black}\hypersetup{linkcolor=black}
	\caption{Left: Initial cycle $Q(\tau)$ ($\tau\in[0,\Delta]$) used for the numerical test case {with the initial positions of the five apparent particles marked}. Right: Projection of the generating trajectory during the first few cycles onto the $x$-$y$-plane.}
	\label{f_projection}
	\endgroup
\end{figure}

\begin{figure}
	\begin{center}
		\includegraphics[width=10cm]{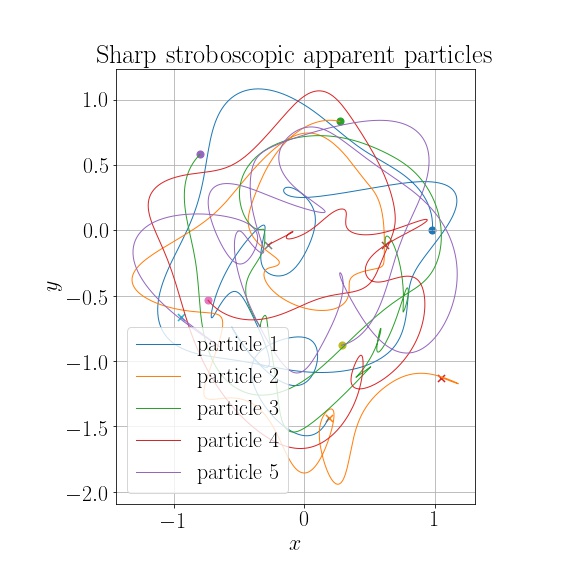}
	\end{center}
	\begingroup\color{black}\hypersetup{linkcolor=black}
	\caption{Trajectories of the five apparent particles in the numerical test case.}
	\label{f_particles}
	\endgroup
\end{figure}

\begin{figure}
	\begin{center}
		\begin{tabular}{cc}
			\includegraphics[width=7.5cm]{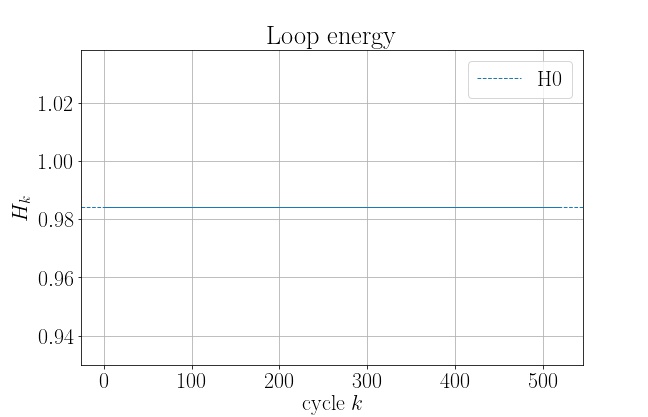}&
			\includegraphics[width=7.5cm]{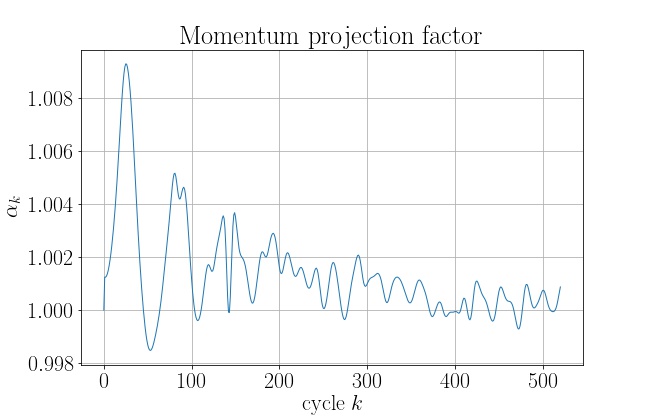}
		\end{tabular}	
	\end{center}
	\begingroup\color{black}\hypersetup{linkcolor=black}
	\caption{
	Left: Diagnostic energy of the {full phase loop over 520 cycle updates}, with
	numerical energy stabilization applied.
	Right: Corresponding momentum rescaling factor
	$\alpha$, which remains close to unity in this
	example. The stabilization does not establish
	energy conservation of the unmodified memory dynamics.
	}
	\label{f_energy}
	\endgroup
\end{figure}

We illustrate the stroboscopic construction in the plane by following
five fixed phase offsets along a single generating trajectory. Assume $c=1$ and consider the space-time coordinates $(t,x,y)$ and the spatial trajectory
\begin{equation}
Q(\tau)=(X(\tau),Y(\tau))\in\R^2.
\end{equation}
Further, set $T(\tau)=\tau$, and then use the soft-core potential 
\begin{equation}
U(r)=A_{\rm rep}e^{-r^2/(2a_{\rm rep}^2)}
-A_{\rm att}e^{-r^2/(2a_{\rm att}^2)}
\label{eq:planar-potential}
\end{equation}
{and use the retarded age $\rho=-\sigma$. With
$d(\rho)=\min(\rho,\Delta-\rho)$ on $[0,\Delta]$, the shape of the window is}
\begin{equation}
\widetilde W(-\rho)=\frac{g(\rho)}{Z}\,\chi_{[0,\Delta]}(\rho)
\quad\text{with}\quad
{g(\rho)=\frac12\left[1+\tanh\!\left(\frac{d(\rho)-\ell}{b}\right)\right]
\quad\text{and}\quad
Z=\int_0^\Delta g(u)\,\dd u.}
\label{eq:B21-kernel-didactic}
\end{equation}
{The vertical dashed lines in Fig.~\ref{f_kernel} are at $\ell=0.14\Delta$
and $\Delta-\ell$, and the transition width is $b=0.016\Delta$. Note that the normalization is such that}
\begin{equation}
	\int_{-\Delta}^0\widetilde{W}(\sigma)\,d\sigma = 1.
\end{equation}
{The simulation uses $N=1000$ equally spaced history phases
$\phi_i=ih$ with $h=\Delta/N$ and $0\le i<N$.
We set $G_{ij}=g((\phi_i-\phi_j)\bmod\Delta)$ for $i\ne j$ and $G_{ii}=0$, excluding the previous sample of the same phase.  The dimensionless quadrature weights are $a_{ij}=G_{ij}/\sum_l G_{il}$ and, since $g(\rho)=g(\Delta-\rho)$, it follows that $G_{ij}=G_{ji}$ and that the translated rows have equal sums. Hence $a_{ij}=a_{ji}$.}
\begin{table}
\caption{Parameter values used for the numerical test case.}
\label{t_parameter_values}
\begin{ruledtabular}
\begin{tabular}{cl}
Parameter&Value\\
\hline
$A_{\rm rep}$&0.32\\
$a_{\rm rep}$&0.33\\
$A_{\rm att}$&0.070\\
$a_{\rm att}$&1.40\\
$\mu$&1\\
$m$&5\\
\hline
$\Delta$&0.35\\
$\delta$&$\Delta/m$\\
phase exclusion&0.14$\Delta$\\
{transition width $b$}&{$0.016\Delta$}\\
{history nodes per $\delta$}&{200}\\
{history nodes per $\Delta$}&{1000}\\
{cycle updates}&{520}\\
\end{tabular}
\end{ruledtabular}
\end{table}
\\
The parameter values are given in Table~\ref{t_parameter_values}, and Fig.~\ref{f_potential} shows $U(r)$ and $dU(r)/dr$, while the kernel function is depicted in Fig.~\ref{f_kernel}.
For the numerical example, we use a predictor-based approximation of the implicit model equations.
First, the new position is predicted and accepted as
\begin{equation}
Q(\tau)=Q^\star(\tau)
=Q(\tau-\Delta)+\Delta v(P(\tau-\Delta)).
\end{equation}
The memory force is then evaluated at this position,
\begin{equation}
F^\star(\tau)
=\int_{-\Delta}^{0}\widetilde W(\sigma)
f\bigl(Q^\star(\tau),Q(\tau+\sigma)\bigr)
\,\dd\sigma,
\end{equation}
and the momentum is updated according to
\begin{equation}
{P^\star(\tau)}=P(\tau-\Delta)+\Delta F^\star(\tau).
\end{equation}
{Here $P^\star$ denotes the provisional momentum before rescaling. The initial positions lie on the nearly circular loop shown in Fig.~\ref{f_projection}, and the initial momenta are predominantly tangential. The memory force uses the full stored cycle. Following five equally spaced phases from one cycle to the next gives the apparent particle trajectories in Fig.~\ref{f_particles}.}\\ 
{To monitor the full cycle, we define a diagnostic energy per phase sample. Let $x_i^k=q^k(i/N)$ and $\pi_i^k=p^k(i/N)$ denote the position and momentum at the $i$th of the $N$ equally spaced history nodes in cycle $k$. For samples of rest mass $\mu$, in units with $c=1$, the diagnostic is}
\begin{equation}
{
H_k =
\frac{1}{N}\sum_{i=0}^{N-1}\sqrt{\mu^2+\|\pi_i^k\|^2}
+\frac{1}{2N}\sum_{i,j=0}^{N-1}
a_{ij}\,U\!\left(\|x_i^k-x_j^k\|\right).
}
\label{eq:planar-loop-energy}
\end{equation}
{The first term is the mean relativistic energy of the history samples, while the second is their mean interaction energy, evaluated with the pair potential $U$ of Eq.~\eqref{eq:planar-potential}. The weight $a_{ij}$ is the normalized memory weight for the phase lag from $j$ to $i$, with $a_{ii}=0$ and $\sum_j a_{ij}=1$. Since $a_{ij}=a_{ji}$, the factor $1/2$ counts each pair once.}\\
{After each cycle we multiply all provisional momenta by a common factor $\alpha_k$ to restore $H_k$ to its initial value $H_0$. This rescaling accounts for the constant diagnostic energy in Fig.~\ref{f_energy}. Although $\alpha_k$ stays close to unity, omitting the correction changes the long-time trajectories.} {Figure~\ref{f_world_trajectory} shows the generating trajectory
$(\tau,Q(\tau))$ for $\tau\in[0,30]$, and Fig.~\ref{f_projection} shows
the planar projection over the first few cycles. The simulation evaluates the memory force on the full
grid of $N=1000$ history phases per cycle. The five colored points mark the
fixed offsets $i\delta$ with $i=0,\ldots,4$. Following each offset across cycles,
at $\tau=k\Delta+i\delta$, gives one of the five apparent trajectories
in Fig.~\ref{f_particles}.}


\section{Multi-species extensions and photon-like samples}
\label{sec:multi-species}

{We now allow a single generating trajectory to represent several apparent species by assigning each phase a species label that repeats from one cycle to the next. The mass of each sample then depends on its species, and the pair force may depend on the species of both samples. We illustrate this construction with two species and then consider separately the kinematics of photon-like samples with zero rest mass.}

\subsection{Species as labels of phase sectors}

We assume that each phase carries one species label from a finite set  $\cF$ of labels,
and this assignment repeats every cycle. The force on a sample of species $a\in\cF$ is then given by 
\begin{equation}
	F_a^k(\theta)=
	\sum_{b\in\cF}
	\int_{\theta-1}^{\theta}
	W_{ab}(\theta,\theta')
	f_{ab}\bigl(q^k(\theta),q^k(\theta')\bigr)\dd\theta'.
	\label{eq:multi-species-force-didactic}
\end{equation}
The binary interaction $f_{ab}$ is generated from $U_{ab}$, where $W_{ab}$ includes only source phases assigned to species $b$:
we take it equal to $W$ on those phases and zero elsewhere. This counts
each stored source once and preserves the total unit memory weight.
Each species has a fixed inertial mass in its velocity law, but the
interaction strengths need not scale with that mass.
Symmetry of the potentials and kernels, i.e.,
\begin{equation}
U_{ab}=U_{ba}
\qquad\text{and}\qquad
W_{ab}(\theta,\theta')=W_{ba}(\theta',\theta),
\end{equation}
for phases occupied by species $a$ and $b$, is sufficient for
reciprocal forces in the instantaneous phase model. The kernel is then
interpreted modulo one cycle. These symmetries need not hold for the
retarded kernel, and finite memory generally need not conserve the
reconstructed many-body energy exactly.
Let us exemplify the above considerations on a two-family example. Let $\cF=\{A,B\}$ and define the soft-core family 
\begin{align}
U_{AA}(r)&=A^{AA}_{\rm rep}e^{-r^2/(2\alpha_{AA}^2)}
        -A^{AA}_{\rm att}e^{-r^2/(2\beta_{AA}^2)},\\
U_{BB}(r)&=A^{BB}_{\rm rep}e^{-r^2/(2\alpha_{BB}^2)}
        -A^{BB}_{\rm att}e^{-r^2/(2\beta_{BB}^2)}\qquad\text{and}\\
U_{AB}(r)&=A^{AB}_{\rm rep}e^{-r^2/(2\alpha_{AB}^2)}
        -A^{AB}_{\rm att}e^{-r^2/(2\beta_{AB}^2)}
\end{align}
of potentials.
This illustrates how different apparent species families
may be encoded without introducing several fundamental
trajectories, subject to the phase-boundary compatibility
conditions discussed below.

\subsection{Photon-like massless special case}

A photon-like phase sector is represented by a massless dispersion relation.  As described above, one can express the velocity as
$
v(p)=\nabla_p E(p),
$
and for massive matter-like samples we introduced 
\begin{equation}
  E(p)=E_M(p)=\sqrt{\mu_M^2c^4+c^2\|p\|^2}.
\end{equation}
For photon-like, i.e., massless samples, on the other hand, we set $\mu_M$ to zero and use
\begin{equation}
  E(p)=E_\gamma(p)=\sqrt{c^2\|p\|^2},
\end{equation}
which leads to the velocity
\begin{equation}
v_\gamma(p)=c\frac{p}{\|p\|},\qquad p\ne0.
\label{eq:photon-dispersion-didactic}
\end{equation}
The multi-species and photon-like constructions are
illustrative extensions whose compatibility at phase-sector
boundaries remains to be established. In particular,
if $Q(\tau)$ and $P(\tau)$ are continuous, then
$[Q(\tau)-Q(\tau-\Delta)]/\Delta$ is continuous,
whereas a discontinuous change of the assigned mass
generally produces a discontinuity in $v(P)$.
This is especially relevant at massive--massless
boundaries, since $\|v_\mu(P)\|<c$ for finite
$\mu>0$, while $\|v_\gamma(P)\|=c$ for $P\neq0$.
Moreover, massless evolution requires $P\neq0$,
since $v_\gamma(0)$ is undefined.
{In the relativistic construction of Section~\ref{sec:relativity},
continuity of the event curve would make the squared four-displacement
between successive samples of a given phase continuous in phase.
For a straight massive tick it equals $-c^2\Delta^2$, while for a
photon-like tick it equals zero. At fixed $\Delta>0$ these sectors
therefore admit no continuous direct join, and we treat their kinematics
separately, since a continuous transition would require a modified tick
prescription at the boundary.} {Candidate couplings between matter and photon-like labels include
$U_{\gamma\gamma}\approx0$ and a nonzero $U_{M\gamma}$.
A joint evolution would also require a boundary prescription and a
massless interaction law.}  A realistic photon sector would require polarization, emission and absorption rules, {gauge structure} and quantum field degrees of freedom.

\section{Quasi-periodic phase processes and effective uncertainty}
\label{sec:quasiperiodic}
{We now consider how an observer's uncertainty about internal phases affects the measured positions and momenta of the apparent particles. We model these phases by a deterministic quasi-periodic process whose initial phases are unknown to the observer. Since all particle labels sample the same process at different offsets, we can examine both the spread of measurements for a single label and the correlations between labels.}\\
Unresolved internal phases of the generating trajectory can
produce correlated fluctuations in the reconstructed observables.
Consider
\begin{equation}
\vartheta(\tau)=\vartheta_0+\omega\tau\mod 2\pi,
\end{equation}
{where $\vartheta$ collects two or more phases whose angular
frequencies $\omega$ have no exact resonance. We model the unknown
initial phases as uniformly distributed over their cycles, independently
of the prescribed trajectory history.} The observed variables are
\begin{align}
Q_{\rm obs}(\tau)&=Q(\tau)+\eta_Q(\vartheta(\tau))\qquad\text{and}\\
P_{\rm obs}(\tau)&=P(\tau)+\eta_P(\vartheta(\tau)),
\end{align}
where {$\eta_Q$ and $\eta_P$ are periodic functions of these
phases with zero mean and finite mean-square amplitudes.} If $\vartheta$ is
unresolved, the observer sees an effective ensemble, and the covariance
matrices are
\begin{equation}
\Sigma_{QQ}=\langle\eta_Q\eta_Q^T\rangle,
\qquad
\Sigma_{PP}=\langle\eta_P\eta_P^T\rangle
\qquad\text{and}\qquad
\Sigma_{QP}=\langle\eta_Q\eta_P^T\rangle,
\end{equation}
where Brackets denote
an average over the uncontrolled initial phases.
In this prescription the apparent particles sample one underlying
trajectory and its phase process at different offsets, allowing
correlated fluctuations. These are classical covariances and do
not imply a quantum uncertainty bound. For typical initial phases, long
records can estimate the phase averages provided the sampling interval
does not lock to a resonance with any combination of the internal
frequencies and the record resolves the relevant slow beats.\\
The common hidden phase process also implies correlations
between different apparent particles. For the
stroboscopic sampling times
$\tau_i^k=k\Delta+i\delta$, the cross-correlation
between labels $i$ and $j$, separated by $\ell$
cycles, is
\begin{equation}
C_{ij}(\ell)
=
C_\eta\bigl(\ell\Delta+(j-i)\delta\bigr),
\end{equation}
where
\begin{equation}
C_\eta(s)=
\left\langle
\eta_Q(\vartheta_0)
\eta_Q(\vartheta_0+\omega s)^T
\right\rangle,
\end{equation}
and the average is taken over the unresolved initial
phases. {Thus the cross-correlations of the added position fluctuations
are given by one phase-correlation function evaluated at label-dependent shifts.} This illustrates how correlated apparent fluctuations
may emerge from a single deterministic process.
However, we stress that these are classical correlations and do not
establish any quantum behavior. A physical realization,
the conversion of model-time shifts into observable
time delays, and experimental tests distinguishing
these correlations from ordinary common noise are
left for future work.

\section{Special relativity: proper-time ticks and an invariant memory window}
\label{sec:relativity}

We now consider a relativistic extension of the stroboscopic construction
and of the position and memory-force laws
\eqref{eq:implicit-Q-didactic}--\eqref{eq:implicit-P-didactic}.
The fundamental object remains the single generating trajectory
$\Gamma(\tau)=(T(\tau),Q(\tau),P(\tau))$ for which apparent particles arise only
when this trajectory is sampled at persistent phases. Our starting
postulate is that one complete model cycle is one {proper-time tick}
of each apparent massive particle. As in Section~\ref{sec:basic-model},
$\Delta$ denotes the cycle length, whereas $\delta=\Delta/m$ is the
spacing between phase samples.

\subsection{Proper-time ticks and coordinate-time reconstruction}

A clock attached to an apparent massive particle advances by one tick
between successive samples of the same phase. Thus, with
$\tau_i^k=k\Delta+i\delta$ and $q_i^k=Q(\tau_i^k)$, we postulate
\begin{equation}
s_i^{k+1}-s_i^k=\Delta,
\label{eq:sr-tick-postulate}
\end{equation}
where $s_i$ is the proper time of apparent particle $i$.
In this precise sense the elapsed proper time equals the elapsed model
time between corresponding samples, i.e., $\tau_i^{k+1}-\tau_i^k=s_i^{k+1}-s_i^k=\Delta$.
This does {not} identify $\tau$ with the proper time of the
intervening generating curve, which is only an encoding object.\\
Now choose any inertial frame $S$ and assign the reconstructed events
\begin{equation}
\mathcal X^\mu(\tau)=(cT(\tau),Q(\tau))\qquad\text{and define}\quad
\eta_{\mu\nu}=\operatorname{diag}(-1,1,1,1).
\label{eq:sr-reconstructed-events}
\end{equation}
Here $T(\tau)$ denotes the physical coordinate time assigned to
these events in $S$ which is distinct from the convenient encoding-clock
choice $T=\tau$ used in the preceding nonrelativistic construction.
For a piecewise inertial reconstruction between successive samples of
the same phase, the proper-time condition gives
\begin{equation}
T(\tau)-T(\tau-\Delta)
=\sqrt{\Delta^2+
	\frac{\|Q(\tau)-Q(\tau-\Delta)\|^2}{c^2}}.
\label{eq:sr-time-tick-reconstruction}
\end{equation}
Thus coordinate times can be reconstructed successively from the
spatial trajectory and an initial time history over one cycle.
No simultaneous configuration
of apparent particles is needed: samples from the same cycle generally
have different coordinate times.\\
For the piecewise inertial reconstruction we define the tick-averaged
four-velocity at the receiving sample by
\begin{equation}
\mathcal U^\mu(\tau)
=\frac{\mathcal X^\mu(\tau)-\mathcal X^\mu(\tau-\Delta)}{\Delta}
=\gamma(\tau)\bigl(c,\bm u(\tau)\bigr)
\qquad \text{with}\quad\mathcal U_\mu\mathcal U^\mu=-c^2,
\label{eq:sr-reconstructed-four-velocity}
\end{equation}
where $\bm u=(Q(\tau)-Q(\tau-\Delta)) /
[T(\tau)-T(\tau-\Delta)]$ and
$\gamma=(1-\|\bm u\|^2/c^2)^{-1/2}$.
In a smooth reconstruction,
$\mathcal U^\mu$ is the tangent to the apparent worldline
with respect to its proper time. In either case, the time increment
in $S$ is $\Delta T=\gamma\Delta$ for inertial motion, while another
observer obtains the corresponding increment by the usual Lorentz
transformation of the same events.

\subsection{Lorentz-invariant selection of remembered events}

The original force integral selects a fixed interval of {model}
time. To select source events that are also in {physical}
time, consider the current sample at $\tau$ and a stored sample at
$\tau+\sigma$ with $\sigma\leq0$. Now we define
\begin{equation}
R^\mu(\tau,\sigma)
=\mathcal X^\mu(\tau+\sigma)-\mathcal X^\mu(\tau)
\end{equation}
and the elapsed coordinate time 
\begin{align}
\Theta(\tau,\sigma)
&=\frac{\mathcal U_\mu(\tau)R^\mu(\tau,\sigma)}{c^2}
\label{eq:sr-invariant-time-lag}\\
&=\gamma(\tau)\left[
T(\tau)-T(\tau+\sigma)
-\frac{\bm u(\tau)\cdot
	\bigl(Q(\tau)-Q(\tau+\sigma)\bigr)}{c^2}
\right]\nonumber
\end{align}
between these events in the instantaneous
rest frame of the {receiving} apparent particle.
Although evaluated using the coordinates of an arbitrary frame $S$,
$\Theta$ is a Lorentz scalar. Thus no separate transformations of the
entire history into the rest frames of all apparent particles are
necessary. Consequently, the proposed extension of the memory-force integral is
\begin{equation}
{\quad
	\widetilde{\mathcal F}^{\mu}(\tau)
	=\int_{-\infty}^{0}
	\widetilde W_{\infty}(\sigma)\,
	H\bigl(\Theta(\tau,\sigma)\bigr)
	H\bigl(\Delta-\Theta(\tau,\sigma)\bigr)
	\mathcal K^\mu(\tau,\sigma)\,\dd\sigma .\quad}
\label{eq:sr-invariant-memory-force}
\end{equation}
Here $H$ is the Heaviside function and $\mathcal K^\mu$ is a
four-vector interaction kernel. The two factors retain precisely those
{already stored} events for which
$0\leq\Theta(\tau,\sigma)\leq\Delta$, meaning that these events lie no more than
one tick into the past in the receiving particle's instantaneous rest
frame.
The weight $\widetilde W_{\infty}$ may extend over the entire model-time
past and need not have the compact support assumed for
$\widetilde W$ in Eq.~\eqref{eq:kernel-support-didactic}.
The integral is therefore retarded in $\tau$, while its physical-time
selection is Lorentz invariant.
For example, a covariant analogue of the central pair force
\eqref{eq:pair-force-didactic} can be obtained by defining
\begin{equation}
\mathcal K^\mu
=\frac{R_\perp^\mu}{r_\perp}
\frac{\dd U}{\dd r}(r_\perp),\qquad\text{where}\quad
R_\perp^\mu
=\left(\delta^\mu{}_{\nu}
+\frac{\mathcal U^\mu\mathcal U_\nu}{c^2}\right)R^\nu
\qquad \text{and}\quad r_\perp=\sqrt{R_{\perp\mu}R_\perp^\mu},
\label{eq:sr-covariant-pair-kernel}
\end{equation}
with its regularized continuation at $r_\perp=0$.
Note that $\mathcal U_\mu\mathcal K^\mu=0$, as required for a four-force acting
on a particle of fixed rest mass, and that 
in the receiving particle's rest frame the  spatial components of $\mathcal K^\mu$ have
the form of the original force $f$.
\\

\paragraph{Consistent position and four-momentum update:}
For a massive phase sector with rest mass $\mu>0$ the coordinate-time
position rule of Eq.~\eqref{eq:implicit-Q-didactic} must be replaced by a
proper-time update, if the spatial momentum $P(\tau)$ is to retain its
usual physical meaning. Let
$\mathcal P^\mu=(E(P)/c,P)$ be the reconstructed four-momentum and set
$\overline{\mathcal P}^\mu(\tau)=
[\mathcal P^\mu(\tau)+\mathcal P^\mu(\tau-\Delta)]/2$.
Here  $E(P)=\sqrt{\mu^2c^4+c^2\|P\|^2}$ is the total energy in the chosen inertial frame. Only for $P=0$, i.e., in the particle's rest frame, does $E(P)=\mu c^2$ hold.
One possible implicit mass-shell-preserving tick update is achieved by the operations
\begin{align}
\mathcal X^\mu(\tau)-\mathcal X^\mu(\tau-\Delta)
=\Delta\mathcal U^\mu(\tau)
\qquad\text{and}\qquad
\mathcal P^\mu(\tau)-\mathcal P^\mu(\tau-\Delta)
=\Delta\widetilde{\mathcal F}^\mu(\tau)
\label{eq:sr-consistent-momentum-update}
\end{align}
with
\begin{align}
\mathcal U^\mu(\tau)
=\frac{c\,\overline{\mathcal P}^\mu(\tau)}
{\sqrt{-\overline{\mathcal P}_\nu(\tau)
		\overline{\mathcal P}^\nu(\tau)}}
\qquad\text{and}\qquad
\mathcal U_\mu(\tau)\widetilde{\mathcal F}^\mu(\tau)=0.
\end{align}
The last condition follows from the kernel in
Eq.~\eqref{eq:sr-covariant-pair-kernel}. Further,
from the coordinate-time increment $T(\tau)-T(\tau-\Delta)=\Delta\mathcal U^0(\tau)/c$ and the spatial displacement
$Q(\tau)-Q(\tau-\Delta)=\Delta(\mathcal U^1,\mathcal U^2,\mathcal U^3)$ follows that
Eq.~\eqref{eq:sr-time-tick-reconstruction} is satisfied. 
Moreover, since $\mathcal U^\mu$ is parallel to the mean four-momentum $\overline{\mathcal P}^\mu$, the orthogonality condition $\mathcal U_\mu\widetilde{\mathcal F}^\mu=0$ implies $\overline{\mathcal P}_\mu\widetilde{\mathcal F}^\mu=0$. Consequently, the discrete momentum update satisfies
\begin{align}
	\mathcal P_\mu(\tau)\mathcal P^\mu(\tau)
	-\mathcal P_\mu(\tau-\Delta)\mathcal P^\mu(\tau-\Delta)\
	=2\Delta\overline{\mathcal P}_\mu
	\widetilde{\mathcal F}^\mu=0.
\end{align}
Thus, the mass-shell condition $\mathcal P_\mu\mathcal P^\mu=-\mu^2c^2$ is preserved exactly at the discrete endpoints, provided it holds initially and the implicit update is solved exactly. This is important to ensure that the rest mass of an apparent particle is conserved.
The two updates are solved
jointly because the memory force depends on the receiving event and on the
four-velocity. 
\\

\paragraph{Photon-like sectors:}
For a massless phase sector with $\mu=0$ the physical four-momentum obeys
$\mathcal P_{\gamma\mu}\mathcal P_\gamma^\mu=0$ and
$E_\gamma=c\|P_\gamma\|$. 
The model cycle $\Delta$ still labels successive
samples, but it cannot represent elapsed photon proper time, which
vanishes. A simple piecewise-null step may instead be written as
\begin{equation}
\mathcal X_\gamma^\mu(\tau)-\mathcal X_\gamma^\mu(\tau-\Delta)
=\Delta\lambda_\gamma\,\mathcal P_\gamma^\mu(\tau-\Delta)
\label{eq:sr-null-position-update}
\end{equation}
with the scaling factor $\lambda_\gamma>0$, (inverse units of mass). 
The photon-like spatial velocity follows directly from the
four-dimensional position update~\eqref{eq:sr-null-position-update}.
With $\mathcal X^\mu=(cT,Q)$ and
$\mathcal P_\gamma^\mu=(E_\gamma/c,P_\gamma)$, its temporal
and spatial components are
\begin{align}
\Delta T
=\Delta\lambda_\gamma\frac{E_\gamma}{c^2}\qquad\text{and}\qquad
\Delta Q
=\Delta\lambda_\gamma P_\gamma,
\end{align}
respectively.
Consequently, the spatial velocity between successive samples is
\begin{equation}
v_\gamma
=
\frac{\Delta Q}{\Delta T}
=
\frac{c^2P_\gamma}{E_\gamma},
\end{equation}
and using the massless dispersion relation
$E_\gamma=c\|P_\gamma\|$ we obtain
\begin{equation}
{
	v_\gamma=c\frac{P_\gamma}{\|P_\gamma\|},
	\qquad\text{and eventually}\quad
	\|v_\gamma\|=c.
}
\end{equation}
Thus, the update yields the speed of light exactly, provided
$P_\gamma\neq0$, $\lambda_\gamma>0$, and the photon
four-momentum remains on the null mass shell. Moreover,
\begin{equation}
\Delta\mathcal X_\mu\Delta\mathcal X^\mu
=
\Delta^2\lambda_\gamma^2
\mathcal P_{\gamma\mu}\mathcal P_\gamma^\mu
=0.
\end{equation}
Hence, successive photon-like samples are null-separated.
Therefore, the model cycle length $\Delta$ parametrizes the
stroboscopic evolution, but does not represent a proper-time
interval for photon-like sectors.\\ 
Since a photon has no rest frame, the
receiver-rest-frame lag $\Theta$ of
Eq.~\eqref{eq:sr-invariant-time-lag} is likewise inapplicable to a
photon receiver. A photon interaction would require a separate
covariant event-selection rule together with a
four-momentum update preserving the null mass shell. Thus the
massless dispersion relation of
Section~\ref{sec:multi-species} is retained, but the massive-sector
proper-time and memory-window prescriptions can not directly be applied to it.

\subsection{Nonrelativistic limit and scope}
\label{sec:sr-low-speed}

For velocities much smaller than $c$, or formally as $c\to\infty$,
Eq.~\eqref{eq:sr-time-tick-reconstruction} gives
$T(\tau)-T(\tau-\Delta)\to\Delta$. With synchronized initial
coordinate-time offsets one has $T(\tau)\to\tau+\mathrm{const}$, and therefore
\begin{equation}
\Theta(\tau,\sigma)\longrightarrow-\sigma
\qquad\text{and}\quad
H(\Theta)H(\Delta-\Theta)
\longrightarrow H(-\sigma)H(\Delta+\sigma).
\end{equation}
{With $\widetilde W_\infty=\widetilde W$ on $[-\Delta,0]$, this
recovers the original time window. For the spatial force, let
$s=T(\tau)-T(\tau+\sigma)$ and
$\bm R=Q(\tau+\sigma)-Q(\tau)$. Equation~\eqref{eq:sr-covariant-pair-kernel}
gives $\bm R_\perp=\bm R+\gamma\bm u\,\Theta$, which tends to
$\bm R+\bm u s$ as $c\to\infty$ at fixed receiver velocity and lag.
In the synchronized preferred frame the limiting spatial force agrees with
Eq.~\eqref{eq:implicit-P-didactic} for a receiver at rest. For a moving
receiver the agreement is approximate when $\|\bm u\|\Delta$ is small on
the length scale over which the pair force varies.}\\
The construction is formulated along the {single} generating
trajectory. Particle indices are needed only for its subsequent
stroboscopic interpretation. The event selection, the proper-time tick
and the illustrative four-force kernel are Lorentz covariant, if the
reconstructed events and $\mathcal U^\mu$ are transformed consistently. 
Then
the coupled update above is a covariant candidate for the complete evolution law.

\section{General relativity: a Lorentz-covariant memory metric}
\label{sec:gravity}

The preceding section reconstructed physical space-time events from a
single generating trajectory and assigned one proper-time tick $\Delta$
to each apparent massive particle. We now represent gravity through a
memory-generated metric, rather than through an additional force. The
construction below is Lorentz covariant in a weak-field Minkowski
background. It is a metric ansatz, not a derivation of the Einstein
field equations or a fully generally covariant theory.

\subsection{Source-frame memory and the metric}

As before, the generating trajectory supplies the reconstructed
events
$\mathcal X^\mu(\tau)=(cT(\tau),Q(\tau))$
and four-momenta
$\mathcal P^\mu(\tau)$, where
$\eta_{\mu\nu}=\operatorname{diag}(-1,1,1,1)$.
Now we consider a trial field point $X^\mu$ and a stored source event
$Y^\mu_\sigma=\mathcal X^\mu(\tau+\sigma)$ with $\sigma<0$ and define
$R^\mu_\sigma=Y^\mu_\sigma-X^\mu$. We use the massive stored source, not the
receiving particle, to specify a local reference frame, and define its background-normalized timelike direction by
\begin{equation}
w_\sigma^\mu
=\frac{c\,\mathcal P^\mu(\tau+\sigma)}
{\sqrt{-\eta_{\alpha\beta}\mathcal P^\alpha(\tau+\sigma)
		\mathcal P^\beta(\tau+\sigma)}}.
\label{eq:gr-source-four-velocity}
\end{equation}
The latter will be used for projections.
{Note} that $\eta_{\mu\nu}w_\sigma^\mu w_\sigma^\nu=-c^2$ and that in the source-frame $w_\sigma^\nu=(c,0,0,0)$.
Now we define the two Lorentz scalars
\begin{equation}
\Theta_\sigma(X)=\frac{w_{\sigma\mu}R_\sigma^\mu}{c^2}\qquad\text{and}\qquad
r_\sigma^2(X)=\eta_{\mu\nu}R_\sigma^\mu R_\sigma^\nu
+\frac{(w_{\sigma\mu}R_\sigma^\mu)^2}{c^2},
\label{eq:gr-source-invariants}
\end{equation}
which, in the instantaneous source rest frame, separate $R^\mu_\sigma$ into the corresponding time and spatial
intervals 
$\Theta_\sigma=T_X-T_{Y_\sigma}$ and
$r_\sigma=\|Q_X-Q_{Y_\sigma}\|$, respectively. Unlike the receiver-frame
window in Eq.~\eqref{eq:sr-invariant-memory-force}, they are
independent of the velocity of the particle probing the metric.
To select stored events the scalar window
\begin{equation}
A_\Delta(\Theta)=H(\Theta)H(\Delta-\Theta)
\label{eq:gr-source-window}
\end{equation}
is used. {In the synchronized nonrelativistic limit the source time approaches
$T(\tau)+\sigma$, so $\Theta_\sigma(X)$ approaches $T_X-T(\tau)-\sigma$.
At the arrival event $X=\mathcal X(\tau)$ the window selects
$-\Delta\le\sigma\le0$. At the departure event
$X=\mathcal X(\tau-\Delta)$, where the explicit update evaluates the
connection, it selects $-2\Delta\le\sigma\le-\Delta$. In both cases
the selected events occupy the cycle immediately preceding the field event.} The history weight $W_g(\sigma)$ extends over $(-\infty,0)$. An auxiliary scalar potential is
\begin{equation}
\Phi_g(X;\tau)=-G\int_{-\infty}^{0}
W_g(\sigma)\,m_\sigma
\frac{A_\Delta(\Theta_\sigma(X))}
{D_\sigma(X)}\,\mathrm{d}\sigma
\qquad \text{with}\qquad D_\sigma=\sqrt{r_\sigma^2+\epsilon_g^2},
\label{eq:memory-potential-gravity}
\end{equation}
where $m_\sigma$ is a scalar source mass, $G \approx 6.6743\times 10^{-11}\; \mathrm{{m^3\,kg^{-1}\,s^{-2}}}$
the Newtonian gravity constant, and $\epsilon_g>0$ a
regularization length. 
\\
The memory windows introduced here and in
Section~\ref{sec:relativity} are illustrative choices.
A causal, light-travel-time-shifted memory window
can alternatively be defined by
\begin{equation}
A_{\mathrm{LC},\Delta}(\Theta,r)
=
H\left(\Theta-\frac{r}{c}\right)
H\left(\Delta-\Theta+\frac{r}{c}\right).
\label{eq:light-cone-window}
\end{equation}
This selects source events satisfying
$r/c\leq\Theta\leq r/c+\Delta$.
The window is Lorentz invariant and restricts
the interaction to the causal past while
retaining a memory interval of duration $\Delta$
shifted by the corresponding light-travel time.
It represents a causal memory band rather than
strict propagation on the light-cone surface.\\
In this work, however, we continue with the window of Eq.~\eqref{eq:gr-source-window} and construct the memory metric such that each source contribution
recovers the standard weak-field metric in its instantaneous
rest frame, where
$g_{00}=-(1+2\Phi_g/c^2)$ and
$g_{ij}=(1-2\Phi_g/c^2)\delta_{ij}$ with $i,j\in\{1,2,3\}$.
For a source four-velocity $w^\mu$, normalized by
$\eta_{\mu\nu}w^\mu w^\nu=-c^2$, the spatial projector is
$h_{\mu\nu}=\eta_{\mu\nu}+w_\mu w_\nu/c^2$.
The corresponding Lorentz-covariant metric can thus be written as
\begin{align}
g_{\mu\nu}
&=-\left(1+\frac{2\Phi_g}{c^2}\right)
\frac{w_\mu w_\nu}{c^2}
+\left(1-\frac{2\Phi_g}{c^2}\right)h_{\mu\nu}
\nonumber\\
&=\eta_{\mu\nu}
-\frac{2\Phi_g}{c^2}
\left(\eta_{\mu\nu}+\frac{2w_\mu w_\nu}{c^2}\right).
\end{align}
Assuming linear superposition in the weak-field limit, we apply
this tensor structure to each stored source contribution, using
its individual four-velocity $w_\sigma^\mu$, which yields the
Lorentz-covariant memory-metric ansatz
\begin{equation}
{\quad
	g_{\mu\nu}(X;\tau)=\eta_{\mu\nu}
	+\frac{2G}{c^2}\int_{-\infty}^{0}
	W_g(\sigma)m_\sigma
	\frac{A_\Delta(\Theta_\sigma(X))}{D_\sigma(X)}
	\left(\eta_{\mu\nu}
	+\frac{2w_{\sigma\mu}w_{\sigma\nu}}{c^2}\right)
	\,\mathrm{d}\sigma .\quad}
\label{eq:gr-covariant-memory-metric}
\end{equation}
Every factor in the integrand is a Lorentz scalar or tensor, so
$g_{\mu\nu}$ transforms as a rank-two tensor under Lorentz changes
of the background coordinates. The test particle's four-velocity
does not appear. For slowly moving sources with a common rest frame,
the metric becomes, to first order in $|\Phi_g|/c^2\ll1$,
\begin{align}
g_{00}&=-\left(1+\frac{2\Phi_g}{c^2}\right),
\label{eq:weak-field-metric-00}\\
g_{ij}&=\left(1-\frac{2\Phi_g}{c^2}\right)\delta_{ij}
\qquad\text{with }i,j\in\{1,2,3\}
\quad\text{and}
\label{eq:weak-field-metric-ij}\\
g_{0i}&=0.
\end{align}
Thus the earlier weak-field ansatz is recovered in the source rest
frame. {Sources in relative motion can produce mixed components $g_{0i}$.
The weak-field expansion requires the metric perturbation to remain small
in the background frame used for the expansion.} Moreover, photon-like sources, which have no rest
frame, require a separate source kernel.

\subsection{Metric derivatives and connection}

The metric is evaluated only where required, i.e.,  along the reconstructed
physical segments, so no field grid is necessary. For later use we define
\begin{equation}
B_{\mu\nu,\sigma}=\eta_{\mu\nu}
+\frac{2w_{\sigma\mu}w_{\sigma\nu}}{c^2}
\qquad\text{and}\qquad
R_{\perp\alpha,\sigma}=R_{\sigma\alpha}
+\frac{(w_\sigma\cdot R_\sigma)w_{\sigma\alpha}}{c^2}.
\end{equation}
In the source-frame, $B_{\sigma}$ is the four dimensional identity matrix and $R_{\perp\sigma}$ the spatial component of the four dimensional distance vector $R_{\sigma}$.
When differentiating with respect to the field point $X$, the stored
source history is held fixed, and the chain rule gives
\begin{equation}
\partial_\alpha\Theta_\sigma=-\frac{w_{\sigma\alpha}}{c^2}
\qquad\text{and}\qquad
\partial_\alpha D_\sigma^{-1}
=\frac{R_{\perp\alpha,\sigma}}{D_\sigma^3},
\end{equation}
and consequently,
\begin{equation}
{\quad
	\partial_\alpha g_{\mu\nu}(X;\tau)
	=\frac{2G}{c^2}\int_{-\infty}^{0}W_g(\sigma)m_\sigma
	B_{\mu\nu,\sigma}
	\left[
	\frac{A_\Delta(\Theta_\sigma)
		R_{\perp\alpha,\sigma}}{D_\sigma^3}
	-\frac{A_\Delta'(\Theta_\sigma)
		w_{\sigma\alpha}}{c^2D_\sigma}
	\right]\,\mathrm{d}\sigma .\quad}
\label{eq:memory-potential-gradient}
\end{equation}
The second term is the derivative of the source-time window and
cannot be omitted. For sharp Heaviside functions it includes boundary
distributions, so a smooth window is preferable in numerical work. Now one obtains the 
Christoffel symbols
\begin{equation}
\Gamma^\mu_{\alpha\beta}(X;\tau)
=\tfrac12 g^{\mu\nu}
(\partial_\alpha g_{\nu\beta}
+\partial_\beta g_{\nu\alpha}
-\partial_\nu g_{\alpha\beta}),
\label{eq:christoffel-definition}
\end{equation}
whereas it is important that $\partial_0$ is retained alongside spatial
derivatives.

\subsection{Position and four-momentum updates}

{Within a prescribed metric snapshot, a massive phase sector of
rest mass $\mu>0$ advances by a proper-time tick $\Delta$ when its
initial momentum is on shell in that metric.} In the metric
constructed above, gravity-only motion obeys
\begin{equation}
\frac{\mathrm{d}\mathcal X^\mu}{\mathrm{d}s}
=\frac{\mathcal P^\mu}{\mu}\qquad\text{and}\qquad
\frac{\mathrm{d}\mathcal P^\mu}{\mathrm{d}s}
=-\frac1\mu\Gamma^\mu_{\alpha\beta}
\mathcal P^\alpha\mathcal P^\beta.
\label{eq:gr-geodesic-equations}
\end{equation}
Note that $g_{\mu\nu}\mathcal P^\mu\mathcal P^\nu=-\mu^2c^2$ (mass-shell condition), meaning that 
the square of the particle's four-momentum length in the space-time metric is constant and solely depends on the rest mass $\mu$.
For a metric snapshot $g^{[\tau]}(X):=g(X;\tau)$, the concise
{one-tick update} is
\begin{align}
	\mathcal X(\tau)
	&=\operatorname{Exp}^{g^{[\tau]}}_{\mathcal X(\tau-\Delta)}
	\!\left(\frac{\Delta}{\mu}\mathcal P(\tau-\Delta)\right)\quad\text{and}
\label{eq:closed-X-update}\\[2pt]
	\mathcal P^\mu(\tau)
	&=\Pi^{g^{[\tau]}\,\mu}{}_{\nu}
	\mathcal P^\nu(\tau-\Delta).
\label{eq:closed-P-update}
\end{align}
Here $\operatorname{Exp}$ integrates a geodesic for proper-time
$\Delta$, and $\Pi$ parallel-transports momentum along that same
segment. For a prescribed consistent snapshot these geometric updates
preserve the mass shell exactly. {At a refresh, let $g_{\rm old}$
and $g_{\rm new}$ denote the two metrics at the common endpoint and
$\mathcal P$ the incoming four-momentum. Its squared norm changes by
$(g_{\rm new}-g_{\rm old})_{\alpha\beta}\mathcal P^\alpha\mathcal P^\beta$.
Successive proper-time or null ticks therefore require a rule for
matching the incoming momentum to the new mass shell. We leave this
matching rule open.} The temporal component of
$\mathcal X$ determines $T(\tau)$ and the spatial components determine
$Q(\tau)$.
For an explicit short-step implementation, for convenience with
$\mathcal X_-:=\mathcal X(\tau-\Delta)$ and
$\mathcal P_-:=\mathcal P(\tau-\Delta)$, one may use
\begin{align}
Q^i(\tau)
&\simeq Q^i_-+\frac{\Delta}{\mu}\mathcal P_-^i
-\frac{\Delta^2}{2\mu^2}
\Gamma^i_{\alpha\beta}(\mathcal X_-)
\mathcal P_-^\alpha\mathcal P_-^\beta\qquad\text{with }i\in\{1,2,3\},
\label{eq:gr-coordinate-update}\\
T(\tau)
&\simeq T_-+\frac{\Delta}{\mu c}\mathcal P_-^0
-\frac{\Delta^2}{2\mu^2c}
\Gamma^0_{\alpha\beta}(\mathcal X_-)
\mathcal P_-^\alpha\mathcal P_-^\beta\qquad\text{and}\\
\mathcal P^\mu(\tau)
&\simeq \mathcal P_-^\mu
-\frac{\Delta}{\mu}
\Gamma^\mu_{\alpha\beta}(\mathcal X_-)
\mathcal P_-^\alpha\mathcal P_-^\beta.
\label{eq:discrete-momentum-update-gravity}
\end{align}
However, these formulas do not preserve the mass shell exactly.
\\
To integrate the generating trajectory in model time, one van proceed as follows:
At each new model time $\tau$, (i) assemble the already generated
history $\{\mathcal X(\tau+\sigma),\mathcal P(\tau+\sigma):\sigma<0\}$,
(ii) construct the source directions $w_\sigma$ according to Eq.~\eqref{eq:gr-source-four-velocity}, 
(iii) evaluate  the memory metric and its derivatives
at {the departure event $X=\mathcal X(\tau-\Delta)$} according to
Eqs.~\eqref{eq:gr-covariant-memory-metric} and
\eqref{eq:memory-potential-gradient}, (iv) compute the Christoffel symbols
$\Gamma^\mu_{\alpha\beta}$ according to Eq.~\eqref{eq:christoffel-definition}, 
(v) {given an initial momentum on the refreshed shell,} update $Q$, $T$, and $\mathcal P$
using Eqs.~\eqref{eq:gr-coordinate-update}--
\eqref{eq:discrete-momentum-update-gravity}, 
(vi) append the accepted new event and momentum to the stored history, and
then repeat. The field values are evaluated on demand, not stored on a
space-time grid. 
\\
Non-gravitational interactions remain explicit memory four-forces.
For a massive sector the momentum update equation becomes

\begin{equation}
\mathcal P^\mu(\tau)
\simeq \mathcal P_-^\mu
-\frac{\Delta}{\mu}
\Gamma^\mu_{\alpha\beta}(\mathcal X_-)
\mathcal P_-^\alpha\mathcal P_-^\beta
+
\Delta\widetilde{\mathcal F}^\mu(\tau)\qquad\text{with}\quad
g_{\mu\nu}\mathcal P^\mu\widetilde{\mathcal F}^\nu=0.
\label{eq:gr-forced-momentum}
\end{equation}
The receiver-dependent Heaviside window from the
preceding section can remain part of this {direct force} law. Its use is a covariant modeling choice, not a derivation of
standard electromagnetic interactions. \\
For photon-like sectors we use the affine step
$\Delta\lambda_\gamma$ instead of a proper-time
increment (as defined in the previous section, $\lambda_\gamma>0$ is a scaling factor). A short-step approximation of the null
geodesic equations gives
\begin{align}
Q^i(\tau)
&\simeq Q^i_-+\Delta\lambda_\gamma\mathcal P_-^i
-\frac{\Delta^2\lambda_\gamma^2}{2}
\Gamma^i_{\alpha\beta}(\mathcal X_-)
\mathcal P_-^\alpha\mathcal P_-^\beta
\qquad\text{with } i\in\{1,2,3\},
\\
T(\tau)
&\simeq T_-+\frac{\Delta\lambda_\gamma}{c}
\mathcal P_-^0
-\frac{\Delta^2\lambda_\gamma^2}{2c}
\Gamma^0_{\alpha\beta}(\mathcal X_-)
\mathcal P_-^\alpha\mathcal P_-^\beta\qquad\text{and}
\\
\mathcal P^\mu(\tau)
&\simeq \mathcal P_-^\mu
-\Delta\lambda_\gamma
\Gamma^\mu_{\alpha\beta}(\mathcal X_-)
\mathcal P_-^\alpha\mathcal P_-^\beta,
\end{align}
whereas the null mass-shell condition
$g_{\mu\nu}\mathcal P_\gamma^\mu
\mathcal P_\gamma^\nu=0$
is only preserved approximately.

\subsection{Scope and limitations}

The tensor-valued source-frame kernel makes the weak-field metric
Lorentz covariant and independent of the test particle's velocity,
while retaining one generating trajectory and proper-time ticks for
massive apparent particles {within each consistently initialized snapshot}. It does not yet establish full general
coordinate covariance: the construction uses a Minkowski background,
a chosen model-time history and an evolving metric.
Neither the Einstein equations nor stress-energy conservation follow from this ansatz. A consistent
choice of source-mass normalization, treatment of self-interaction, and a covariant extension beyond the
weak-field background remain to be developed.

\section{Conclusions}
\label{sec:conclusions}

We have presented a single-trajectory toy model with rolling retarded memory. Apparent particles arise as stroboscopic samples over one phase cycle. Weighted classical force sums arise formally under slow cycle evolution and phase quadrature, while the stated two-scale assumptions give a candidate phase-continuum description. {Massive species can be assigned to phase sectors subject to the boundary compatibility conditions. A separate massless prescription gives null segments for photon-like labels.} Further, quasi-periodic unresolved phases can generate effective classical uncertainties and phase correlations, and effective fields may be interpreted as memory reconstructions. Finally, Lorentz-covariant examples describe proper-time ticks and observer-dependent coordinate-time spacing of stroboscopic samples. In addition, a weak-field memory-metric ansatz illustrates how the framework may accommodate a geometrical interpretation of gravitation.\\
The model remains speculative. Its current contribution is not an empirically confirmed new theory, but a compact and deliberately exploratory viewpoint for examining how apparent multiplicity, field-like forces, and uncertainty-like behavior may emerge from one memory-bearing, deterministic trajectory. In particular, the non-gravitational memory integrals, the gravitational metric kernel, and the unresolved hidden-phase process are illustrative choices, not uniquely derived physical laws. Further, for successive metric snapshots remain open.
\\
A genuine new physical prediction would require a quantitative deviation from standard classical, relativistic, or quantum theory. Possible future directions include finite-memory corrections, phase-memory contributions to interference, or correlations arising from a common hidden phase process. At present these are research directions, not established consequences.\\
The safer and more useful claim is conceptual: the model provides a new viewpoint. It suggests that particles, fields, species, and uncertainty-like phenomena can be explored as different reconstructions of one underlying memory-bearing object. This may help organize analogies among many-body mechanics, field theory, and quantum-like phase phenomena. However, the model is not presented as a replacement for special or general relativity or quantum mechanics. It is a reconstruction framework whose correspondence with familiar structures depends on the stated regularity, scale, and reconstruction assumptions.\\
We emphasize that the model does not yet make experimentally distinguishable predictions nor claim to derive the known laws of physics. Its principal purpose is to demonstrate the considerable flexibility of the stroboscopic single-trajectory approach and, above all, to stimulate further research. Refinements that might ultimately account for a broader range of physics, together with rigorous mathematical proofs and quantitative validation, are left to future work.\\
{Further research directions could, in particular, aim at an extension of the stroboscopic view to classical quantum physics. To explore quantum entanglement, for instance, one could model spin measurements
along independently chosen axes for two stroboscopic phase labels and test
the resulting correlations against the Bell inequality violated by entangled
electron spins~\cite{Bell1964,CHSH1969,Hensen2015}.}


\begin{thebibliography}{99}

\bibitem{Feynman1949}
R. P. Feynman, ``The theory of positrons,'' \emph{Physical Review} \textbf{76}, 749--759 (1949).

\bibitem{FeynmanNobel}
R. P. Feynman, Nobel Lecture: ``The development of the space-time view of quantum electrodynamics'' (1965).

\bibitem{Stueckelberg1941}
E. C. G. Stueckelberg, ``Remarque a propos de la creation de paires de particules en theorie de relativite,'' \emph{Helvetica Physica Acta} \textbf{14}, 588--594 (1941).

\bibitem{Bohm1952}
D. Bohm, ``A suggested interpretation of the quantum theory in terms of hidden variables. I and II,'' \emph{Physical Review} \textbf{85}, 166--193 (1952).

\bibitem{Durr2009}
D. Duerr and S. Teufel, \emph{Bohmian Mechanics}. Springer (2009).

\bibitem{Nelson1966}
E. Nelson, ``Derivation of the Schrodinger equation from Newtonian mechanics,'' \emph{Physical Review} \textbf{150}, 1079--1085 (1966).

\bibitem{Madelung1927}
E. Madelung, ``Quantentheorie in hydrodynamischer Form,'' \emph{Zeitschrift fuer Physik} \textbf{40}, 322--326 (1927).

\bibitem{tHooft2016}
G. 't Hooft, \emph{The Cellular Automaton Interpretation of Quantum Mechanics}. Springer (2016).

\bibitem{Couder2005}
Y. Couder, E. Fort, C.-H. Gautier, and A. Boudaoud, ``From bouncing to floating: noncoalescence of drops on a fluid bath,'' \emph{Physical Review Letters} \textbf{94}, 177801 (2005).

\bibitem{Bush2015}
J. W. M. Bush, ``Pilot-wave hydrodynamics,'' \emph{Annual Review of Fluid Mechanics} \textbf{47}, 269--292 (2015).

\bibitem{Bell1964}
J. S. Bell, ``On the Einstein Podolsky Rosen paradox,'' \emph{Physics} \textbf{1}, 195--200 (1964).

\bibitem{KochenSpecker1967}
S. Kochen and E. P. Specker, ``The problem of hidden variables in quantum mechanics,'' \emph{Journal of Mathematics and Mechanics} \textbf{17}, 59--87 (1967).

\bibitem{Heisenberg1927}
W. Heisenberg, ``Ueber den anschaulichen Inhalt der quantentheoretischen Kinematik und Mechanik,'' \emph{Zeitschrift fuer Physik} \textbf{43}, 172--198 (1927).

\bibitem{Robertson1929}
H. P. Robertson, ``The uncertainty principle,'' \emph{Physical Review} \textbf{34}, 163--164 (1929).

\bibitem{Einstein1905}
A. Einstein, ``Zur Elektrodynamik bewegter Koerper,'' \emph{Annalen der Physik} \textbf{17}, 891--921 (1905).

\bibitem{Minkowski1908}
H. Minkowski, ``Raum und Zeit,'' Jahresversammlung der Deutschen Mathematiker-Vereinigung (1908).

\bibitem{Dirac1927}
P. A. M. Dirac, ``The quantum theory of the emission and absorption of radiation,'' \emph{Proceedings of the Royal Society A} \textbf{114}, 243--265 (1927).

\bibitem{MandelWolf1995}
L. Mandel and E. Wolf, \emph{Optical Coherence and Quantum Optics}. Cambridge University Press (1995).

\bibitem{Carroll1997}
S. M. Carroll, \emph{Lecture Notes on General Relativity},
arXiv:gr-qc/9712019 (1997), Sections 3--4.

\bibitem{TongGR}
D. Tong, \emph{General Relativity}, lecture notes, Section 5.1.2,
\url{https://www.damtp.cam.ac.uk/user/tong/gr/grhtml/S5.html}.

\bibitem{Oza2013}
A. U. Oza, R. R. Rosales, and J. W. M. Bush,
``A trajectory equation for walking droplets: hydrodynamic pilot-wave theory,''
\emph{Journal of Fluid Mechanics} \textbf{737}, 552--570 (2013),
doi:10.1017/jfm.2013.581.

\bibitem{Marino2018}
{F. Marino and G. Giacomelli, ``Spatiotemporal description of long-delayed systems: Ruling the dynamics,''
\emph{Physical Review E} \textbf{98}, 060201(R) (2018), doi:10.1103/PhysRevE.98.060201.}

\bibitem{CHSH1969}
{J. F. Clauser, M. A. Horne, A. Shimony, and R. A. Holt,
``Proposed experiment to test local hidden-variable theories,''
\emph{Physical Review Letters} \textbf{23}, 880--884 (1969),
doi:10.1103/PhysRevLett.23.880.}

\bibitem{Hensen2015}
{B. Hensen et al.,
``Loophole-free Bell inequality violation using electron spins separated by 1.3 kilometres,''
\emph{Nature} \textbf{526}, 682--686 (2015), doi:10.1038/nature15759.}

\end{thebibliography}
\end{document}